\pdfoutput=1
\documentclass[letterpaper]{article} 
\usepackage{aaai2027}  
\nocopyright 
\usepackage[hyphens]{url}  
\usepackage{graphicx} 
\usepackage{natbib}  
\usepackage{caption} 
\usepackage{booktabs}
\usepackage{multirow}
\usepackage{amsmath}
\usepackage{amssymb}

\newcommand{\oes}{\textsc{OES}}
\newcommand{\cbaseline}{\texttt{C0}}
\newcommand{\cintervention}{\texttt{C1}}

\title{Don't Over-Engineer It: AI Coding Agents Write Too Much Code,\\and a Short Prompt Reduces It\thanks{Accepted at the AAAI-27 Workshop on Agentic Software Engineering (AgenticSE), Montr\'eal, 2027.}}
\author{
    Jay Desai,
    Fanyou Wu,
    Srinivasan H. Sengamedu
}
\affiliations{
    Amazon\\
    jdesa@amazon.com, fanyouwu@amazon.com, sengamed@amazon.com
}

\begin{document}
\maketitle

\begin{abstract}
AI coding agents routinely produce correct solutions that include far more code than necessary, adding unrequested tests, documentation, refactoring and error handling beyond what the task requires. We formalize this phenomenon as \emph{over-engineering} and introduce the Over-Engineering Score (\oes{}), a family of metrics comparing the size and location of an agent's patch with the reference solution. Analyzing 6,790 agent--task pairs from 14 public agents on SWE-bench Verified, we find that over-engineering is pervasive (median \oes{} between 0.67 and 8.20$\times$ the reference size, depending on the agent) and that a ``Goldilocks zone'' of 1--1.5$\times$ the reference has the highest resolution rate (59.6\% vs.\ 34.8\% for patches above 10$\times$), an association that persists under difficulty controls. A short system-prompt constraint that tells the agent to make the minimal change and not to add tests, documentation, type annotations, error handling or refactoring unless asked reduces mean \oes{} by 40\% across 14 models from 7 providers (13 of 14 models; median per-model reduction 43\%), mostly by stopping edits to files the reference fix does not touch. Much of what it removes is unrequested test code: excluding test files, the reduction is 14\%. It also cuts input tokens per task for 13 of 14 models, by up to 42\%, and mean \oes{} also falls for every model on SWE-bench Multilingual and Pro. Resolution does not change significantly in aggregate on any benchmark, and per-model effects go both ways.
\end{abstract}

\section{Introduction}
\label{sec:intro}

A developer asks an AI coding agent to change one Django default: make \texttt{SECURE\_REFERRER\_POLICY} default to \texttt{'same-origin'} (SWE-bench task django-12419). The human fix changes two lines. GPT-5.4 returns a 17-line patch: the same two lines, plus an 8-line rewrite of the setting's documentation and a new 7-line unit test. The patch is correct, since it passes all tests, but it is \emph{over-engineered}: 8.5$\times$ the size of the fix the task needed. Given our short minimality prompt, the same model returns exactly the two-line fix, which also passes. Pass/fail metrics such as the SWE-bench resolve rate \citep{jimenez2024swebench} score the two patches the same, yet every extra line has to be reviewed and kept. This is not an edge case. Across 14 public agents on SWE-bench Verified, the median agent patch is 0.67--8.20$\times$ the size of the reference solution, and 1.3\% of patches exceed 100$\times$ the reference.

We call this phenomenon \emph{over-engineering} and argue it is a systematic failure mode, not a harmless quirk. Our analysis of 6,790 agent--task pairs reveals an inverted U between patch size and success: patches in a narrow ``Goldilocks zone'' of 1--1.5$\times$ the reference size resolve at 59.6\%, while heavily over-engineered patches ($>$10$\times$) resolve at only 34.8\%. The peak persists within human difficulty tiers and within tasks, but it is observational, so we read it as an association between right-sized patches and success, not as proof that extra code causes failure.

Why do agents over-engineer? One account consistent with our data, though not tested here, is an \emph{RLHF helpfulness bias}: models tuned on human preferences may learn that thorough, comprehensive answers score higher, a pattern related to the sycophancy documented by \citet{sharma2023sycophancy}. In conversation a bias toward ``doing more'' is often desirable; in software engineering, where the target is the smallest change that fixes the issue, it produces unnecessary edits. We return to this account and its confounds in \S\ref{sec:discussion}.

\begin{figure*}[t]
\centering
\includegraphics[width=\textwidth]{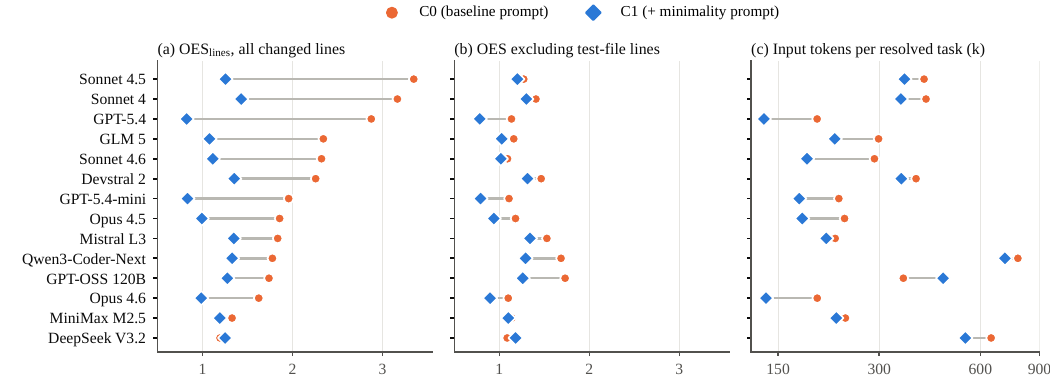}
\caption{Per-model effect of the minimality constraint on SWE-bench Verified (\cbaseline{} $\to$ \cintervention{}; dashed line = reference size). (a)~Mean \oes{}\textsubscript{lines}. (b)~The same with test-file lines removed. (c)~Input tokens per resolved task (log scale). Models are sorted by baseline \oes{}.}
\label{fig:dumbbell}
\end{figure*}

We show that the behavior can be counteracted with a short instruction prepended to the agent's system prompt:
\begin{quote}\itshape
``CRITICAL BEHAVIORAL CONSTRAINT: Make the MINIMAL change needed to solve the problem. Do not add tests, documentation, type annotations, error handling, or refactoring unless explicitly requested. Your patch should modify as few lines as possible while correctly resolving the issue.''
\end{quote}
On all 500 Verified tasks, this constraint reduces mean \oes{} by 40\% on average across 14 models from 7 providers (95\% bootstrap CI 29--50\%; median per-model reduction 43\%), for 13 of 14 models, and cuts input tokens per task for 13 of 14 models, by up to 42\% (Table~\ref{tab:main}; Figure~\ref{fig:dumbbell} shows the per-model changes in size and in tokens per resolved task). It works mainly as a \emph{focus} constraint rather than a brevity constraint: it stops agents from editing files the reference fix never touches, most of which are unrequested test files. Its effect on resolution is model-dependent: pooled over models the change is $+$0.6~pp and not significant, and after multiplicity correction GPT-5.4 regresses while Sonnet~4.6 improves (\S\ref{sec:resolve}). Mean \oes{} also falls for every model on SWE-bench Multilingual and Pro, and on SWE-agent \citep{yang2024sweagent} the same constraint raises one model's resolution from 50.0\% to 62.6\%. Just as ``Let's think step by step'' \citep{kojima2022large} changed reasoning behavior with a short prompt, a short constraint changes how much code agents write.

Our contribution is empirical and diagnostic, not a new agent architecture: (1)~the \textbf{Over-Engineering Score}, a metric family that measures patch inflation relative to a reference fix beyond pass/fail (\S\ref{sec:oes}); (2)~a \textbf{prevalence study} of 14 public agents showing that over-engineering is common and that resolution peaks in a Goldilocks zone near the reference size (\S\ref{sec:prevalence}); and (3)~a \textbf{controlled prompt intervention} on 14 models and three benchmarks, with a sentence ablation and paired statistics (\S\ref{sec:results}).

\section{Related Work}
\label{sec:related}

\paragraph{SWE agents and benchmarks.} LLM agents now carry out multi-step tasks in many settings, from task-oriented dialogue in enterprise applications \citep{xu2024hragent} to software engineering. SWE-bench \citep{jimenez2024swebench} established the standard evaluation for coding agents with real GitHub issues and executable test suites. SWE-agent \citep{yang2024sweagent} introduced agent--computer interfaces for navigating and editing repositories. Agentless \citep{xia2024agentless} showed that a simple three-phase pipeline (localization, repair and patch validation) can compete with complex agentic systems, early evidence that less autonomy can yield reliable patches. OpenHands \citep{wang2024openhands} unified these approaches in an open platform, and SWE-bench Multilingual, released with SWE-smith \citep{yang2025swesmith}, and SWE-bench Pro \citep{deng2025swebenchpro} extend evaluation to other languages and harder enterprise tasks. These benchmarks score correctness; we add a measurement of how much code a patch changes and where.

\paragraph{Agent failure analysis.} \citet{majgaonkar2025understanding} find that failed trajectories are longer and more variable. \citet{xue2025pagent} build a taxonomy of coding-agent failures and a program-analysis repair system; our intervention needs only a system-prompt change. \citet{cuadron2025saber} show that deviations in environment-changing actions reduce agent success on tool-use benchmarks, so extra actions are not free. \citet{chen2025patchpatterns} compare agent and gold patches on SWE-bench Verified and find that agents often modify different files and functions than the developers did. Closest to our test-file finding, \citet{chen2026agenttests} find that how often agents write tests is only weakly tied to resolution.

\paragraph{Self-repair and prompt-level interventions.} Reflexion \citep{shinn2023reflexion} lets agents improve through verbal self-reflection after failures, and \citet{huang2023selfcorrect} show that LLMs struggle to self-correct without external feedback, which motivates explicit constraints given before execution. Chain-of-thought prompting \citep{wei2022chain}, its zero-shot variant \citep{kojima2022large} and Plan-and-Solve \citep{wang2023planandsolve} show that short prompts can change model behavior without retraining. Constitutional AI \citep{bai2022constitutional} trains models to follow a written list of principles through self-critique and revision; our constraint is a written rule applied only at inference time.

\paragraph{RLHF and over-helpfulness.} \citet{sharma2023sycophancy} show that sycophancy, telling users what they want to hear, is a general behavior of RLHF-tuned assistants and is driven in part by human preference judgments. Over-engineering may be a coding analogue of this bias, but they do not study code, and we do not test the link.

\section{The Over-Engineering Problem}
\label{sec:problem}

\subsection{Definition}
\label{sec:oe-definition}

An agent \emph{over-engineers} when its patch includes code changes beyond the minimal set required to resolve the task. The definition is scope-neutral: it applies whether the extra changes are tests, documentation, refactoring or any other modification the task does not ask for. Over-engineering can co-occur with correctness, since a patch may pass all tests while containing substantial unnecessary code, which makes it invisible to the resolve rate. The minimal set is not observable, so we measure against the human reference (gold) patch. The reference is one fix that maintainers accepted, not the unique correct or best solution, and a correct patch that differs from it in structure or location is not necessarily worse. \oes{} therefore measures size and location relative to the reference; it is not a measure of semantic equivalence or a correctness oracle, and correctness is measured separately by the held-out tests.

\subsection{The Over-Engineering Score (\oes{})}
\label{sec:oes}

For a task, let $A$ be the number of lines the agent's patch changes (added plus removed) and $G$ the number the gold patch changes. Split $A$ into $A_{\text{in}}$, the agent's changed lines in files that the gold patch modifies, and $A_{\text{out}} = A - A_{\text{in}}$, those in all other files. The size and location metrics are
\begin{gather}
\oes_{\text{lines}} = A \,/\, G, \qquad \oes_{\text{focus}} = A_{\text{in}} \,/\, A, \label{eq:lines}\\
\oes_{\text{scope}} = A_{\text{in}} \,/\, G, \qquad \oes_{\text{creep}} = A_{\text{out}} \,/\, G. \label{eq:scope}
\end{gather}
In file-overlap terms, scope and creep count the agent's lines in true-positive and false-positive files, both normalized by the reference size, and focus is the line-weighted share of agent edits in true-positive files. By construction $\oes_{\text{lines}} = \oes_{\text{scope}} + \oes_{\text{creep}}$ for every task, and therefore also for means over the same patches. $\oes_{\text{code}}$ is $\oes_{\text{lines}}$ restricted to functional Python lines (no blank lines, comments or docstrings); it removes non-functional lines only, so a semantically equivalent rewrite still counts as changed code. Line precision and recall compare the sets $L_a$ and $L_g$ of (file, line number) pairs modified by the agent and gold patches: precision is $|L_a \cap L_g| \,/\, |L_a|$ and recall is $|L_a \cap L_g| \,/\, |L_g|$. Because SWE-bench keeps tests in a separate held-out test patch, we also report $\oes_{\text{non-test}}$, which drops agent lines in test files. Table~\ref{tab:oes-metrics} lists the ranges.

\begin{table}[t]
\centering
\small
\setlength{\tabcolsep}{3pt}
\begin{tabular}{@{}lp{4.9cm}c@{}}
\toprule
\textbf{Metric} & \textbf{Per task} & \textbf{Range} \\
\midrule
\oes{}\textsubscript{lines} & agent lines / gold lines & $[0,\infty)$ \\
\oes{}\textsubscript{code} & as above, functional Python lines only & $[0,\infty)$ \\
\oes{}\textsubscript{non-test} & as above, agent lines outside test files & $[0,\infty)$ \\
\oes{}\textsubscript{scope} & agent lines in gold files / gold lines & $[0,\infty)$ \\
\oes{}\textsubscript{creep} & agent lines in other files / gold lines & $[0,\infty)$ \\
\oes{}\textsubscript{focus} & agent lines in gold files / agent lines & $[0,1]$ \\
Precision & shared changed lines / agent changed lines & $[0,1]$ \\
Recall & shared changed lines / gold changed lines & $[0,1]$ \\
\bottomrule
\end{tabular}
\caption{The \oes{} family. Ratios are non-negative and unbounded; overlap metrics are fractions.}
\label{tab:oes-metrics}
\end{table}

\paragraph{Normalization and the empty reference.} The ratio metrics are normalized by the reference size, so 1 means as many changed lines as the human fix; they are unbounded above, so we report means with and without capping each task at 10$\times$. All ratios are undefined when the gold patch is empty. Every reference patch in our three benchmarks is non-empty; for a ``fix it if there is a bug'' task whose correct answer is no change, patch presence would be the right measure, not \oes{}.

\paragraph{Aggregation.} \oes{} is right-skewed: most tasks sit near 1 and a few reach 5--50$\times$. For prevalence across heterogeneous public agents we report per-agent medians. For the paired \cbaseline{}/\cintervention{} comparison we report, for each model, the \textbf{uncapped mean over submitted (non-empty) patches}, because the effect concentrates in the tail and the task-level median is already 1.00 at baseline for 13 of 14 models. The headline reduction is the mean over models of each model's relative reduction; next to it we give the median per-model reduction, a 95\% bootstrap CI over models, the 10$\times$-capped variant and the paired subset of tasks with a patch in both conditions. Empty patches are counted separately, and resolve rate is resolved/$N$ over all tasks.

\subsection{Prevalence and the Goldilocks Zone}
\label{sec:prevalence}

We compute \oes{}\textsubscript{lines} on the published patches of 14 public agents on SWE-bench Verified (2024-vintage systems such as SWE-agent, OpenHands, Agentless and AutoCodeRover on GPT-4o and Claude~3.x models; Table~\ref{tab:exp1-agents}). Together they give 6,790 agent--task pairs, 6,788 of them with non-empty patches. Over-engineering is pervasive: 11 of the 14 agents have a median above 1, so more than half of their submitted patches are larger than the reference. The three highest medians (Tools/Haiku 8.20$\times$, SWE-agent/3.5~Sonnet 6.50$\times$, OpenHands 5.60$\times$) come from agents with extended tool-use loops; since these agents combine different frameworks with different models, over-engineering is a function of both. A few extreme outliers (90 patches above 100$\times$) edit non-code files such as certificate bundles; we keep them but use medians.

\begin{table}[t]
\centering
\small
\begin{tabular}{@{}lrrrr@{}}
\toprule
\textbf{Agent} & \textbf{N} & \textbf{Res\%} & \textbf{Median} & \textbf{Mean} \\
\midrule
SWE-agent (3.7 Sonnet)    & 497 & 62.8 & 1.27 & 6.18 \\
OpenHands (Sonnet)        & 494 & 53.6 & 5.60 & 365.91 \\
AutoCodeRover (Sonnet)    & 496 & 46.6 & 0.97 & 1.40 \\
Honeycomb                 & 442 & 45.9 & 2.85 & 10.77 \\
Solver                    & 498 & 45.6 & 1.82 & 5.16 \\
Gru                       & 499 & 45.3 & 0.75 & 2.00 \\
Tools (Haiku)             & 484 & 41.9 & 8.20 & 118.71 \\
Composio SweKit           & 500 & 40.6 & 1.50 & 6.55 \\
Agentless (GPT-4o)        & 496 & 39.1 & 0.67 & 0.98 \\
SWE-agent (3.5 Sonnet)    & 489 & 34.4 & 6.50 & 27.90 \\
MASAI (GPT-4o)            & 478 & 34.1 & 1.15 & 1.97 \\
SWE-agent (GPT-4o)        & 450 & 25.8 & 2.00 & 48.93 \\
Lingma (72B)              & 485 & 25.8 & 1.22 & 3.35 \\
EPAM AI Run (GPT-4o)      & 482 & 24.9 & 1.50 & 23.32 \\
\bottomrule
\end{tabular}
\caption{\oes{}\textsubscript{lines} of 14 public agents on SWE-bench Verified, computed from their published patches. Means are inflated by a few patches that edit non-code files.}
\label{tab:exp1-agents}
\end{table}

\begin{table}[t]
\centering
\small
\begin{tabular}{@{}lrrr@{}}
\toprule
\textbf{\oes{}\textsubscript{lines} range} & \textbf{Pairs} & \textbf{Resolved} & \textbf{Rate} \\
\midrule
Minimal ($<$1$\times$) & 2,113 & 722 & 34.2\% \\
Slight (1--1.5$\times$) & 1,168 & 696 & \textbf{59.6\%} \\
\quad of which exactly 1.0 & 619 & 473 & 76.4\% \\
Moderate (1.5--3$\times$) & 1,022 & 414 & 40.5\% \\
Heavy (3--5$\times$) & 693 & 258 & 37.2\% \\
Severe (5--10$\times$) & 760 & 306 & 40.3\% \\
Extreme ($>$10$\times$) & 1,034 & 360 & 34.8\% \\
\bottomrule
\end{tabular}
\caption{Resolution by \oes{} range, pooled over 14 public agents (6,790 agent--task pairs; the 2 empty patches fall in the $<$1$\times$ bin). \oes{} is computed for every submitted patch, resolved or not.}
\label{tab:goldilocks}
\end{table}

\begin{table}[t]
\centering
\small
\setlength{\tabcolsep}{3pt}
\begin{tabular}{@{}lrcccccc@{}}
\toprule
\textbf{Tier} & \textbf{N} & \textbf{$<$1} & \textbf{1--1.5} & \textbf{1.5--3} & \textbf{3--5} & \textbf{5--10} & \textbf{$>$10} \\
\midrule
$<$15 min & 2650 & 60.1 & \textbf{78.8} & 54.9 & 49.0 & 51.9 & 45.8 \\
15 m--1 h & 3530 & 31.7 & \textbf{44.0} & 33.1 & 29.4 & 32.9 & 25.9 \\
1--4 h & 569 & 2.8 & 16.4 & 18.6 & 14.3 & 5.9 & 15.0 \\
$>$4 h & 41 & 5.9 & 25.0 & 0.0 & -- & -- & 50.0 \\
 
\bottomrule
\end{tabular}
\caption{Resolution (\%) by human difficulty tier and \oes{} bin, public agents. Dashes mark empty bins.}
\label{tab:tier}
\end{table}

\paragraph{The Goldilocks zone.} Stratifying all pairs by \oes{} range reveals an inverted U between patch size and success (Table~\ref{tab:goldilocks}): patches of 1--1.5$\times$ the reference resolve at 59.6\%, against 34.2\% for minimal and 34.8\% for extreme patches. The association is observational and pooled over agents of different competence, so we check it against difficulty. SWE-bench Verified ships a human estimate of fix time per task, and median reference size rises across these tiers (Spearman $\rho=0.52$). Within tiers, the 1--1.5$\times$ bin is the strict maximum in the two tiers that hold 91\% of pairs (Table~\ref{tab:tier}). Within tasks, on the 381 tasks that received both a 1--1.5$\times$ patch and one above 3$\times$ from different agents, the former resolve at 50.4\% and the latter at 40.7\% (Mantel--Haenszel odds ratio 2.26 with task fixed, $p=1.4\times10^{-13}$). A logistic regression with agent and difficulty effects gives every other bin a lower odds of resolution than the Goldilocks zone (odds ratios 0.26--0.49, all $p<10^{-7}$ with task-clustered standard errors). The pooled near-equality of the $<$1$\times$ and $>$10$\times$ bins is partly a difficulty artifact, since hard tasks fall disproportionately into the $<$1$\times$ bin; after the controls, oversized patches are the more consistently disadvantaged. Two caveats remain. More than half of the Goldilocks bin (619 of 1,168) consists of patches with exactly the reference's line count, plausibly the reference fix itself, which resolve at 76.4\%. And no control separates size from competence entirely. We therefore treat the Goldilocks zone as motivation for the intervention, not as a causal estimate.

\subsection{Taxonomy}

\begin{table}[t]
\centering
\small
\setlength{\tabcolsep}{3pt}
\begin{tabular}{@{}lp{4.6cm}r@{}}
\toprule
\textbf{Category} & \textbf{Description} & \textbf{\%} \\
\midrule
Unsolicited tests & new tests, fixtures or changed test expectations & 32.7 \\
Rewriting & different algorithm or control flow than the reference & 29.0 \\
Scope expansion & fix applied to more locations or modules & 17.3 \\
Defensive code & extra guards, checks, validation, error handling & 10.8 \\
Documentation & new or changed comments and docstrings & 7.5 \\
Cosmetic & formatting, naming, quoting & 2.7 \\
 
\bottomrule
\end{tabular}
\caption{Categories of 770 judge labels on the 681 extra hunks of 500 \cbaseline{} patches with $\oes{}>1.5$ from 18 models (single-coded); shares of labels, not prevalence.}
\label{tab:taxonomy}
\end{table}

An LLM judge (Claude Opus~4.6) gave \emph{open-coded} labels, free-text descriptions written for each extra diff hunk without a predefined category list, giving 770 labels on the 681 extra hunks of 500 over-engineered (\oes{}$>$1.5) \cbaseline{} patches; a second pass clustered the labels into eight categories, which we merge into six (Table~\ref{tab:taxonomy}; details in Appendix~\ref{app:taxonomy}). Unsolicited tests are the largest (32.7\% of labels), followed by rewriting the fix differently from the reference, applying it to more places, defensive code, documentation and cosmetic edits. The test labels agree with a path rule on 99.5\% of the 418 patches from the studied models; the other categories are not validated.

\section{Intervention Design}
\label{sec:intervention}

\paragraph{Design principles.} The intervention must need no training, no fine-tuning and no architectural change, and it must be a text string added to the agent's existing system prompt, so that any practitioner can adopt it with any model.

\paragraph{Conditions.} \cbaseline{} is our agent's base system prompt, which is already mildly minimality-aware: it says ``Make the smallest correct fix. Do not refactor or restructure beyond what's needed'' (Appendix~\ref{app:prompts}). \cintervention{} prepends the three-sentence constraint quoted in \S\ref{sec:intro}: a minimality sentence, a prohibition sentence naming the over-engineering categories of the taxonomy, and a line-count sentence. We therefore measure the marginal effect of an explicit constraint on top of a mild guideline, a conservative comparison. The ``unless explicitly requested'' clause leaves room for tasks that ask for more. The constraint is generic: it never names SWE-bench, the reference patch or \oes{}, and we apply the same text unchanged to all three benchmarks and to SWE-agent; correctness is still judged by each benchmark's held-out test patch, which is never applied to the agent's repository.

\paragraph{What ``do not add tests'' means.} The instruction suppresses committing unsolicited new test files as part of the patch; it does not ask the agent not to verify its fix. In our main scaffold the agent has no shell and cannot run tests at all, and in all three benchmarks correctness is graded by a separate held-out test patch. Almost no task asks for tests: an LLM judge labelled 492 of the 500 Verified issues as requesting only a fix, and 2 as requesting tests. Reference patches touch a test file in 0 of 500 Verified, 1 of 300 Multilingual and 12 of 666 Pro tasks. In this setting, an agent-written test is code outside the human fix that no one has run; \citet{chen2026agenttests} likewise find that test writing is only weakly tied to resolution. In a scaffold where agents execute their own tests, the right instruction is probably ``do not \emph{commit} unrequested tests'', which we did not test.

\section{Results}
\label{sec:results}

\paragraph{Setup.} \label{sec:setup} Each model runs in a lightweight agent with six tools (\texttt{FindFile}, \texttt{ViewCode}, \texttt{SearchCode}, \texttt{EditFile}, \texttt{CreateFile}, \texttt{Finish}) and \emph{no shell}, with temperature 0, up to 4,096 output tokens per call, a budget of 20 tool calls (40 on Multilingual) and a 10-minute timeout. Only the system prompt differs between conditions, and each (model, condition) cell is a single run. We test 14 models from 7 providers: Claude Sonnet~4, 4.5 and 4.6 and Opus~4.5 and 4.6 \citep{anthropic2025claude}; GPT-5.4 \citep{openai2025gpt54}, GPT-5.4-mini \citep{openai2026gpt54mini} and GPT-OSS~120B \citep{openai2025gptoss}; Devstral~2 \citep{mistral2025devstral} and Mistral Large~3 \citep{mistral2025mistral3}; GLM~5 \citep{zhipu2025glm5}; Qwen3-Coder-Next \citep{cao2026qwen3codernext}; MiniMax M2.5 \citep{minimax2026m25}; and DeepSeek V3.2 \citep{deepseek2025v32} (versions and access paths in Appendix~\ref{app:access}). Benchmarks are SWE-bench Verified (500 Python tasks, 14 models), SWE-bench Multilingual (300 tasks in nine other languages, 13 models) and SWE-bench Pro (666 of 731 tasks; the other 65 all come from \texttt{protonmail/webclients}, whose pinned commits no longer resolve; 13 models). GPT-5.4-mini was run on Verified only. Every non-empty patch is scored with the official Docker harness; empty patches and patches that do not apply count as unresolved. The scaffold is deliberately simpler than SWE-agent or OpenHands, so absolute resolve rates (17--62\% on Verified) are below the leaderboard; we compare conditions within the same scaffold.

\paragraph{Statistics.} For \oes{} we use paired Wilcoxon signed-rank tests \citep{wilcoxon1992individual} on tasks with a patch in both conditions, per model (Bonferroni-corrected over models) and pooled. For resolution we use McNemar's test \citep{mcnemar1947note} per model (Holm-corrected) and pooled, with a task-level bootstrap CI, plus across-model $t$, Wilcoxon and sign tests on the per-model differences. Pooled tests treat (model, task) cells as independent and are therefore descriptive. All $p$-values are two-sided.

\begin{table*}[t]
\centering
\small
\setlength{\tabcolsep}{4.5pt}
\begin{tabular}{@{}lcccccccc@{}}
\toprule
& \multicolumn{3}{c}{\textbf{\oes{}\textsubscript{lines}}} & \textbf{Patch \%} & \multicolumn{3}{c}{\textbf{Resolved} (of 500)} & \textbf{Input tokens} \\
\cmidrule(lr){2-4}\cmidrule(lr){6-8}
\textbf{Model} & mean \cbaseline{}$\to$\cintervention{} & $\Delta$ & median & \cbaseline{}$\to$\cintervention{} & \cbaseline{}$\to$\cintervention{} & $\Delta$pp & 95\% CI & $\Delta$ per task \\
\midrule
\multicolumn{9}{@{}l}{\textit{Anthropic}} \\
\quad Sonnet 4.5 & 3.35$\to$1.26$^\dagger$ & $-$62\% & 1.00$\to$1.00 & 59$\to$63 & 217$\to$230 & $+$2.6 & [$-$0.5, $+$5.7] & $-$7\% \\
\quad Sonnet 4 & 3.17$\to$1.43$^\dagger$ & $-$55\% & 1.00$\to$1.00 & 58$\to$63 & 192$\to$208 & $+$3.2 & [$+$0.2, $+$6.2] & $-$9\% \\
\quad Sonnet 4.6 & 2.32$\to$1.11$^\dagger$ & $-$52\% & 1.00$\to$1.00 & 69$\to$77 & 261$\to$293 & $+$6.4$^\ast$ & [$+$2.9, $+$9.9] & $-$29\% \\
\quad Opus 4.5 & 1.86$\to$0.99$^\dagger$ & $-$47\% & 1.00$\to$1.00 & 80$\to$83 & 302$\to$310 & $+$1.6 & [$-$0.9, $+$4.1] & $-$23\% \\
\quad Opus 4.6 & 1.62$\to$0.99$^\dagger$ & $-$39\% & 1.00$\to$0.96 & 74$\to$77 & 278$\to$290 & $+$2.4 & [$-$0.4, $+$5.2] & $-$27\% \\
\midrule
\multicolumn{9}{@{}l}{\textit{Z.AI}} \\
\quad GLM 5 & 2.34$\to$1.08$^\dagger$ & $-$54\% & 1.00$\to$0.89 & 68$\to$74 & 235$\to$244 & $+$1.8 & [$-$1.7, $+$5.3] & $-$23\% \\
\midrule
\multicolumn{9}{@{}l}{\textit{Mistral}} \\
\quad Devstral 2 & 2.26$\to$1.35$^\dagger$ & $-$40\% & 1.00$\to$1.00 & 58$\to$59 & 180$\to$182 & $+$0.4 & [$-$2.6, $+$3.4] & $-$9\% \\
\quad Mistral L3 & 1.84$\to$1.35$^\dagger$ & $-$27\% & 1.00$\to$0.86 & 74$\to$72 & 183$\to$186 & $+$0.6 & [$-$3.0, $+$4.2] & $-$4\% \\
\midrule
\multicolumn{9}{@{}l}{\textit{OpenAI}} \\
\quad GPT-OSS 120B & 1.74$\to$1.28$^\dagger$ & $-$27\% & 1.00$\to$0.89 & 35$\to$32 & 107$\to$84 & $-$4.6 & [$-$8.1, $-$1.1] & $+$3\% \\
\quad GPT-5.4 & 2.88$\to$0.82$^\dagger$ & $-$71\% & 1.53$\to$0.67 & 76$\to$71 & 236$\to$198 & $-$7.6$^\ast$ & [$-$11.3, $-$3.9] & $-$42\% \\
\quad GPT-5.4-mini & 1.96$\to$0.83$^\dagger$ & $-$57\% & 1.00$\to$0.53 & 91$\to$89 & 199$\to$186 & $-$2.6 & [$-$6.2, $+$1.0] & $-$29\% \\
\midrule
\multicolumn{9}{@{}l}{\textit{Qwen}} \\
\quad Qwen3-Coder-Next & 1.78$\to$1.33 & $-$25\% & 1.00$\to$1.00 & 31$\to$31 & 110$\to$116 & $+$1.2 & [$-$1.8, $+$4.2] & $-$4\% \\
\midrule
\multicolumn{9}{@{}l}{\textit{MiniMax}} \\
\quad MiniMax M2.5 & 1.33$\to$1.19$^\dagger$ & $-$10\% & 1.00$\to$1.00 & 71$\to$72 & 245$\to$244 & $-$0.2 & [$-$3.5, $+$3.1] & $-$6\% \\
\midrule
\multicolumn{9}{@{}l}{\textit{DeepSeek}} \\
\quad DeepSeek V3.2 & 1.19$\to$1.25 & $+$5\% & 1.00$\to$1.00 & 29$\to$36 & 104$\to$123 & $+$3.8 & [$+$0.0, $+$7.6] & $-$1\% \\
\midrule
Mean over models & \multicolumn{2}{c}{$-$40\% (CI 29--50\%)} & median $-$43\% & & & $+$0.6 & & $-$15\% \\
 
\bottomrule
\end{tabular}
\caption{\cbaseline{} vs.\ \cintervention{} on SWE-bench Verified. \oes{} means are uncapped over submitted patches; medians are task-level. Patch \% is the share of the 500 tasks with a non-empty patch. $^\dagger$~per-model paired Wilcoxon on \oes{} significant after Bonferroni correction; $^\ast$~per-model McNemar on resolution significant after Holm correction; the CI is a paired Wald interval. The bottom row gives the mean of per-model relative reductions with its 95\% bootstrap CI over models, the median per-model reduction, and the means of the per-model resolve and token changes.}
\label{tab:main}
\end{table*}

\subsection{Intervention Results on Verified}
\label{sec:size}

Table~\ref{tab:main} gives per-model results. Mean \oes{}\textsubscript{lines} falls for 13 of 14 models; DeepSeek V3.2 is the exception (1.19$\to$1.25). The mean of the per-model reductions is 40\% (95\% bootstrap CI over models 29--50\%). It is 36\% with patches capped at 10$\times$, and the median per-model reduction is 43\%. On the paired subset the mean reduction is 40\% and \oes{} falls for 14 of 14 models. The per-model paired Wilcoxon test is significant after Bonferroni correction for 12 of 14 models; the exceptions are Qwen3-Coder-Next and DeepSeek V3.2. Pooled over models, the paired Wilcoxon test gives $p\approx10^{-176}$. Because the task-level median is already 1.00 at baseline for 13 of 14 models, the constraint acts mostly as a \emph{tail guardrail}: the share of patches more than twice the reference falls from 23.3\% to 9.1\% (mean over models). Under \cintervention{} the median stays at 1.00 for 8 models; for the other six (Opus~4.6, GLM~5, Mistral~L3, GPT-OSS~120B, GPT-5.4 and GPT-5.4-mini) it falls below 1 (0.53--0.96), so their whole distribution shifts down. Patch rates are maintained or improved for 10 of 14 models.

\paragraph{Token savings.} Input tokens per task fall for 13 of 14 models: by 1\% for DeepSeek V3.2, 29\% for Sonnet~4.6 and 42\% for GPT-5.4. GPT-OSS~120B is the exception at $+$3\%. Input tokens per \emph{resolved} task fall for 13 of 14 models, by 15\% on average.

\paragraph{Resolution.} \label{sec:resolve} A smaller patch matters in practice only if correctness does not suffer, so we test resolution directly. Resolution is maintained or improved for 10 of 14 models. Pooled over models, the change is $+$0.6~pp (95\% CI [$-$0.2, $+$1.6]; McNemar $p=0.17$, descriptive). The across-model tests agree (mean $+$0.6~pp, $t$-test $p=0.51$; Wilcoxon $p=0.29$; 10 of 14 positive, sign test $p=0.18$). We therefore claim no significant change in either direction, and in particular no gain. Four models change at $p<0.05$ before correction: Sonnet~4 ($+$3.2~pp), Sonnet~4.6 ($+$6.4~pp), GPT-5.4 ($-$7.6~pp) and GPT-OSS~120B ($-$4.6~pp). With a Holm correction over the 14 per-model McNemar tests, two changes remain significant: GPT-5.4's drop and Sonnet~4.6's gain ($+$6.4~pp). Opus~4.5 changes by $+$1.6~pp (302$\to$310). Per-model changes of about 2~pp are within run-to-run noise (Appendix~\ref{app:resolve}).

\subsection{A Focus Constraint, Not a Brevity Constraint}
\label{sec:focus}
\label{sec:where}

\begin{table}[t]
\centering
\small
\setlength{\tabcolsep}{4pt}
\begin{tabular}{@{}lccc@{}}
\toprule
\textbf{Model} & \oes{}\textsubscript{scope} & \oes{}\textsubscript{creep} & \textbf{Test lines (\%)} \\
\midrule
Sonnet 4.5 & 1.24$\to$1.14 & 2.11$\to$0.11 & 47$\to$7 \\
Sonnet 4 & 1.37$\to$1.18 & 1.80$\to$0.25 & 40$\to$10 \\
Sonnet 4.6 & 1.03$\to$0.96 & 1.30$\to$0.16 & 46$\to$6 \\
Opus 4.5 & 1.06$\to$0.87 & 0.80$\to$0.12 & 28$\to$9 \\
Opus 4.6 & 1.04$\to$0.83 & 0.58$\to$0.15 & 26$\to$6 \\
\midrule
GLM 5 & 1.10$\to$0.98 & 1.25$\to$0.10 & 42$\to$5 \\
\midrule
Devstral 2 & 1.25$\to$1.25 & 1.00$\to$0.10 & 28$\to$4 \\
Mistral L3 & 1.27$\to$1.17 & 0.57$\to$0.18 & 13$\to$2 \\
\midrule
GPT-OSS 120B & 1.64$\to$1.04 & 0.10$\to$0.23 & 1$\to$1 \\
GPT-5.4 & 1.02$\to$0.67 & 1.86$\to$0.16 & 53$\to$5 \\
GPT-5.4-mini & 0.86$\to$0.60 & 1.10$\to$0.23 & 38$\to$4 \\
\midrule
Qwen3-Coder-Next & 1.57$\to$1.19 & 0.21$\to$0.14 & 7$\to$4 \\
\midrule
MiniMax M2.5 & 1.03$\to$1.03 & 0.30$\to$0.16 & 9$\to$4 \\
\midrule
DeepSeek V3.2 & 1.09$\to$1.15 & 0.11$\to$0.10 & 8$\to$9 \\
 
\bottomrule
\end{tabular}
\caption{Decomposition on Verified (\cbaseline{}$\to$\cintervention{}). Scope + creep = \oes{}\textsubscript{lines} of Table~\ref{tab:main}. The last column is the share of all patch lines that lie in test files.}
\label{tab:decomp}
\end{table}

\paragraph{Scope versus creep.} Decomposing \oes{}\textsubscript{lines} into edits in gold files (scope) and edits elsewhere (creep) shows how the constraint works. For the five Claude models, \oes{}\textsubscript{creep} falls by 74--95\% while \oes{}\textsubscript{scope} falls by only 7--20\% (Table~\ref{tab:decomp}). Creep falls more than scope, in relative terms, for 13 of 14 models, and the drop in creep accounts for 81\% of the drop in mean \oes{} (means over models). The constraint mostly does not make agents write less in the right files; it stops them from wandering into files the human fix never touched. The pattern is not universal. GPT-5.4 and GPT-5.4-mini also shrink within the reference files (scope $-$35\% and $-$30\%), consistent with their very small \cintervention{} patches (median \oes{} 0.67 and 0.53), and GPT-OSS~120B is the only model whose creep rises (0.10$\to$0.23).

\paragraph{Precision and focus.} File-level focus rises from 80\% to 92\% (mean over models), for 12 of 14 models. Line precision rises for 14 of 14 models (by up to 0.23; mean 0.46$\to$0.55), while line recall falls slightly (0.48$\to$0.45). \oes{}\textsubscript{code} falls for 13 of 14 models, by 7--68\% (DeepSeek V3.2 rises by 13\%), so the reduction is not only documentation.

\begin{table}[t]
\centering
\small
\setlength{\tabcolsep}{2.2pt}
\begin{tabular}{@{}lccccc@{}}
\toprule
\textbf{Condition} & \oes{}\textsubscript{lines} & \textbf{Excess} & \oes{}\textsubscript{creep} & \textbf{Res.\ \%} & \textbf{Tok (k)} \\
\midrule
\cbaseline{} & 2.12 & 1.32 & 0.93 & 40.7 & 127 \\
\cbaseline{}, tests deleted & 1.30 & 0.54 & 0.11 & 40.6 & 127 \\
\cintervention{} & 1.16 & 0.44 & 0.16 & 41.3 & 109 \\
 
\bottomrule
\end{tabular}
\caption{Post-hoc test deletion vs.\ the prompt on Verified. \oes{} columns are means over models of per-model means over submitted patches; ``Excess'' is excess-only \oes{} over all lines (for \cintervention{} it still includes some test lines; its non-test excess is 0.39); resolved is pooled over 14 models $\times$ 500 tasks; tokens are input tokens per task.}
\label{tab:strip}
\end{table}

\paragraph{What the creep is.} Most of the creep is unrequested test code. Of the 1,544 non-reference files the 14 models touch at baseline, 1,219 (79\%) are test files, and test-file lines make up 26--53\% of all patch lines for nine models. When we drop test-file lines, the mean \oes{} reduction falls from 40\% to \textbf{14\%} (95\% CI over models 8.5--19.7\%), and \oes{} still falls for 13 of 14 models. Deleting test files from \cbaseline{} patches after the run reduces mean \oes{} by 34\% at unchanged resolution but saves no tokens (Table~\ref{tab:strip}; details in Appendix~\ref{app:strip}); the constraint additionally removes part of the non-test excess and spares the steps spent writing tests. The largest non-test reductions are for GPT-5.4 (31\%), GPT-5.4-mini (29\%) and GPT-OSS~120B (27\%).

\subsection{Cross-Model Patterns}
\label{sec:cross-model}

\paragraph{Size tiers.} Binning models by parameter estimates from \citet{li2026incompressibleknowledge} (Appendix Table~\ref{tab:size-tiers}), the large tier (the five Claude models) over-engineers most at baseline (mean \oes{} 2.46) and shrinks most ($-$51\%); the medium and small tiers start lower (1.92 for both) and shrink by 36\% and 31\%. With three tiers drawn from different providers, this does not isolate any training factor.

\paragraph{When minimality costs correctness.} The three OpenAI-trained models account for the largest resolve regressions (GPT-5.4 $-$7.6~pp, GPT-OSS~120B $-$4.6~pp, GPT-5.4-mini $-$2.6~pp). All three submit more empty patches under \cintervention{} (GPT-5.4 118$\to$147, GPT-5.4-mini 46$\to$57, GPT-OSS~120B 325$\to$338), and their median submitted patch falls below the reference size (\cintervention{} medians 0.67, 0.53 and 0.89). This is not a matter of baseline terseness: GPT-5.4 has the highest baseline median of the 14 models (1.53). For these models the constraint can tip a task into a too-small patch or no patch at all.

\subsection{Sentence Ablation}
\label{sec:ablation}

\begin{table}[t]
\centering
\small
\setlength{\tabcolsep}{2.6pt}
\begin{tabular}{@{}llccccc@{}}
\toprule
& & \multicolumn{2}{c}{\oes{}\textsubscript{lines}} & \textbf{Patch} & \textbf{Resolved} & \textbf{Tok} \\
\cmidrule(lr){3-4}
\textbf{Model} & \textbf{Arm} & mean (vs.\ \cbaseline{}) & cap10 & \% & /500 (\%) & k \\
\midrule
\multirow{4}{*}{Opus 4.5} & \cbaseline{} & 1.86  & 1.69 & 80 & 302 (60.4) & 142.9 \\
 & S1 & 1.35 ($-$27\%) & 1.23 & 76 & 272 (54.4) & 131.8 \\
 & S2 & 1.17 ($-$37\%) & 1.09 & 83 & 299 (59.8) & 111.3 \\
 & \cintervention{} & 0.99 ($-$47\%) & 0.99 & 83 & 310 (62.0) & 109.8 \\
\midrule
\multirow{4}{*}{Sonnet 4.6} & \cbaseline{} & 2.32  & 2.13 & 69 & 261 (52.2) & 151.5 \\
 & S1 & 1.27 ($-$45\%) & 1.22 & 75 & 278 (55.6) & 122.2 \\
 & S2 & 1.00 ($-$57\%) & 0.97 & 72 & 269 (53.8) & 110.5 \\
 & \cintervention{} & 1.11 ($-$52\%) & 1.03 & 77 & 293 (58.6) & 107.1 \\
\midrule
\multirow{4}{*}{GPT-5.4} & \cbaseline{} & 2.88  & 2.56 & 76 & 236 (47.2) & 92.5 \\
 & S1 & 1.59 ($-$45\%) & 1.58 & 64 & 190 (38.0) & 60.7 \\
 & S2 & 1.01 ($-$65\%) & 0.99 & 70 & 198 (39.6) & 50.2 \\
 & \cintervention{} & 0.82 ($-$71\%) & 0.82 & 71 & 198 (39.6) & 53.9 \\
 
\bottomrule
\end{tabular}
\caption{Sentence ablation on Verified (500 tasks per arm). S1 drops the prohibition sentence, S2 drops the minimality sentence; both keep the line-count sentence. \cbaseline{} and \cintervention{} are the runs of Table~\ref{tab:main}. ``cap10'' is the 10$\times$-capped mean.}
\label{tab:ablation}
\end{table}

We drop one of the first two sentences of \cintervention{} at a time and run each arm on three models (Table~\ref{tab:ablation}). S1 keeps the minimality sentence and S2 the prohibition sentence; both keep the third sentence (``Your patch should modify as few lines as possible\ldots''), so the ablation does not isolate that sentence. Each arm reduces \oes{} for all three models: S1 by 27--45\% and S2 by 37--65\%. The prohibition sentence is the stronger lever: S2 gives a lower \oes{} than S1 for every model, in both runs of each arm. The full prompt gives the lowest \oes{} for Opus~4.5 and GPT-5.4 (2 of 3 models). For Sonnet~4.6, S2 (1.00) is below the full prompt (1.11), so combining the sentences does not help every model. Resolution shows no consistent ordering across arms. For Opus~4.5, S1 solves fewer tasks than \cbaseline{} (272 vs.\ 302), S2 about as many (299) and the full prompt slightly more (310). The effect is therefore tied to the explicit prohibition of unsolicited additions, not only to the word ``minimal''.

\subsection{Other Benchmarks and SWE-agent}
\label{sec:replication}

\begin{table}[t]
\centering
\small
\setlength{\tabcolsep}{2pt}
\begin{tabular}{@{}lccc@{}}
\toprule
& \textbf{Verified} & \textbf{Multilingual} & \textbf{Pro} \\
\midrule
Models / tasks & 14 / 500 & 13 / 300 & 13 / 666 \\
Call budget & 20 & 40 & 20 \\
Baseline mean \oes{} & 1.19--3.35 & 1.25--6.21 & 0.49--0.94 \\
\oes{} down & 13/14 & 13/13 & 13/13 \\
Mean \oes{} reduction & 40\% & 45\% & (24\%) \\
\oes{} sig.\ per model & 12/14 & 11/13 & 12/13 \\
Pooled \oes{} test $p$ & $10^{-176}$ & $10^{-157}$ & $10^{-141}$ \\
Tokens per task down & 13/14 & 12/13 & 11/13 \\
Resolve up / down & 10/4 & 7/6 & 9/3 \\
Holm-sig.\ resolve & S4.6$\uparrow$ G5.4$\downarrow$ & none & none \\
Pooled resolve $\Delta$pp & $+$0.6 & $-$0.3 & $+$0.4 \\
\quad 95\% CI & [$-$0.2, $+$1.6] & [$-$1.5, $+$0.9] & [$-$0.2, $+$1.1] \\
\quad McNemar $p$ & 0.17 & 0.72 & 0.25 \\
\quad across models, $t$ $p$ & 0.51 & 0.74 & 0.09 \\
 
\bottomrule
\end{tabular}
\caption{Summary across benchmarks, \cbaseline{}$\to$\cintervention{}. Multilingual uses final patches and 299 tasks for \oes{}. On Pro, baseline \oes{} is below 1, so the reduction mostly moves patches further below the reference (bracketed). \oes{} tests are paired Wilcoxon (per model Bonferroni-corrected); resolve tests are McNemar (per model Holm-corrected). Per-model tables are in Appendix~\ref{app:ml} and~\ref{app:pro}.}
\label{tab:bench}
\end{table}

\begin{table}[t]
\centering
\small
\setlength{\tabcolsep}{3pt}
\begin{tabular}{@{}lccc@{}}
\toprule
\textbf{Benchmark} & \textbf{Test lines \%} & \textbf{\oes{} reduction} & \textbf{Non-test reduction} \\
\midrule
Verified & 28$\to$5 & $-$40\% (13/14) & $-$14\% (13/14) \\
Multilingual & 37$\to$11 & $-$45\% (13/13) & $-$20\% (13/13) \\
Pro & 11$\to$3 & $-$24\% (13/13) & $-$14\% (13/13) \\
 
\bottomrule
\end{tabular}
\caption{Test share of patch lines (mean over models, \cbaseline{}$\to$\cintervention{}) and mean per-model reductions of \oes{}\textsubscript{lines} and \oes{}\textsubscript{non-test} (models with a reduction in brackets). Multilingual uses 299 tasks; Multilingual and Pro use the language-aware test rule.}
\label{tab:mlprotest}
\end{table}

\paragraph{Multilingual.} On 300 tasks in nine non-Python languages, run with a 40-call budget, we use each agent's final patch. Mean \oes{} falls for 13 of 13 models (mean reduction 45\% over 299 tasks; baseline means 1.25--6.21), so the size reduction replicates; one vendored-file task is excluded from the \oes{} means (Appendix~\ref{app:mlsens}). Input tokens per task fall for 12 of 13 models. Resolution does not change significantly (pooled $-$0.3~pp, 95\% CI [$-$1.5, $+$0.9]; across models $t$-test $p=0.74$; Table~\ref{tab:bench}): it rises for 7 models and falls for 6, and no per-model change survives Holm correction. With a language-aware test-file rule, test lines fall from 37\% to 11\% of patch lines (mean over models; 2--64\% at baseline) and non-test \oes{} falls by 20\% (13 of 13 models) against 45\% overall (Table~\ref{tab:mlprotest}).

\paragraph{Pro.} On SWE-bench Pro, baseline \oes{} is already below 1 for every model (0.49--0.94): under a 20-call budget, agents change less than Pro's large reference patches. The constraint lowers \oes{} further for all 13 models, mostly by moving patches further below the reference, so on Pro it tightens scope rather than removing bloat (excess-only \oes{} is small and falls from 0.20 to 0.08). Tokens fall for 11 of 13 models, and the resolve change is $+$0.4~pp, which is not significant; no per-model change is significant even before correction.

\paragraph{SWE-agent, one model.} With SWE-agent v1.1.0 (bash, editor, 150-call budget) and Sonnet~4.6 on Verified, resolution rises from 50.0\% to 62.6\% (250$\to$313; McNemar $p=3.5\times10^{-11}$). Every non-empty patch in both conditions was scored (324 and 411). Most of this gain comes from fewer empty submissions (176$\to$89 empty patches). Mean \oes{} on submitted patches falls from 3.43 to 2.01 (10$\times$-capped 1.87$\to$1.45), and the share above 2$\times$ falls from 20\% to 13\%. In this shell-equipped scaffold the agent commits few test files (17 of 324 baseline patches; 7\% of patch lines), so the reduction is mostly non-test (non-test \oes{} 3.17$\to$1.91). This is one model in one scaffold; we do not generalize from it.

\section{Discussion}
\label{sec:discussion}

\paragraph{Task adherence, not code quality.} We define over-engineering relative to the task, not to absolute code quality. A patch that adds a helpful test may be better code in isolation but goes beyond an issue that says ``fix this bug''. In Verified, 492 of 500 issues request only a fix, so tests and documentation added on those tasks are unsolicited by the issue. A preference for such additions could also come from a scaffold's prompt, but scaffold, task, model and budget are fixed across \cbaseline{} and \cintervention{}, so it is shared by both conditions.

\paragraph{Minimality is not good engineering.} Minimality is the wrong goal when a task needs refactoring or a new abstraction, or when the minimal edit adds technical debt, for example by duplicating a constant instead of parametrizing it; the ``unless explicitly requested'' clause covers only the first case. On these benchmarks the constraint mainly removes edits to files outside the human fix, but \oes{}\textsubscript{scope} is still a size measure, so we cannot say the remaining patches are better designed.

\paragraph{Practical implications.} The constraint's simplicity is its main appeal: a practitioner can add it to an agent's system prompt with no retraining or infrastructure change. The token savings matter for teams that run agents at scale; for Opus~4.6, one of the more expensive models we evaluate, input tokens per task fall by 27\%. Review effort also grows with the size and spread of a change, and under the constraint far fewer patches are more than twice the reference (23\% to 9\%) or touch files the reference never touched (28\% to 11\%); we did not measure review time, so we claim only smaller and more localized patches. Because its effect on resolution is model-dependent, and it can push some models into too-small or empty patches, it is worth A/B-testing per model and deployment, not shipping everywhere by default. Our evidence covers reference-anchored bug-fix tasks; deployment beyond that setting should be tested, not assumed.

\paragraph{Why agents over-engineer.} Our results are consistent with an RLHF helpfulness account: the largest models over-engineer most at baseline and shrink most (\S\ref{sec:cross-model}). They do not demonstrate it. Model scale, provider, training recipe, pretraining conventions and the coding data each model saw all vary together across our 14 models, and the scaffold and task uncertainty may also push toward extra code. The right test is a matched comparison of base and instruction-tuned checkpoints of the same model, which we leave to future work (Appendix~\ref{sec:root-cause}); controlled synthetic-language probes of model mechanisms \citep{desai2024lolameme} could complement it.

\section{Conclusion}

Over-engineering is pervasive, and it is not associated with success. Across 14 public agents on SWE-bench Verified, median patches are 0.67--8.20$\times$ the reference size, and resolution peaks in a Goldilocks zone of 1--1.5$\times$ even under difficulty controls. A short system-prompt constraint reduces mean \oes{} by 40\% across 14 models from 7 providers, for 13 of 14 models, and cuts input tokens per task for 13 of 14, mainly by stopping edits outside the files the reference fix touches; most of what it removes is unrequested test code, and excluding test files the reduction is 14\%. Mean \oes{} also falls for every model on SWE-bench Multilingual and Pro, while resolution does not change significantly in aggregate and moves in both directions per model. It requires no training and no architectural change, but should be evaluated per model before deployment. The broader lesson is one of economy: the best patch is often the smallest one that solves the problem, and agents can be told so.

\section*{Limitations}
\label{sec:limitations}

\oes{} requires a reference patch, so it applies only to benchmarks with expert-written fixes, and it measures distance from that fix, not necessity, semantic equivalence or maintainability; we have no human review of whether \cbaseline{} or \cintervention{} patches would be merged. The test-file rule is path-based, and the task-request labels and taxonomy come from one LLM judge without human validation. The main scaffold is a six-tool, no-shell agent with a 20-call budget, far from production scaffolds; we tested one external scaffold (SWE-agent) with one model, and the share of test code is scaffold-dependent. All three benchmarks are SWE-bench-style issue-fixing tasks; we did not evaluate feature development, SWE-bench Live or deployed repositories. Each cell is a single run at temperature 0, and API inference is not fully deterministic. The prevalence agents are 2024 systems, whereas the intervention models are 2026 ones. Several candidate models were incompatible with the scaffold's tool-use protocol and were not run.

\section*{Ethics Statement}
All experiments use public benchmark data; no human subjects or private data are involved. The intervention constrains agents toward smaller, more focused changes and does not enable new capabilities.

\bibliography{references}

\appendix
\section*{Technical Appendix}
This appendix gives supplementary detail. The main paper is self-contained without it.

\section{Prompts}
\label{app:prompts}

\paragraph{Base system prompt (\cbaseline{}).} The base prompt is adapted from the open-source moatless-tools agent, with our six tools substituted in:

\begin{quote}\footnotesize\ttfamily
You are an autonomous AI assistant with superior programming skills. You are working autonomously and cannot communicate with the user. You must rely on the available tools.\\
\# Workflow\\
1. Understand the Task: Read the issue carefully. Identify which code needs to change.\\
2. Locate Code: Use FindFile, ViewCode, SearchCode to find relevant code.\\
3. Modify Code: Use EditFile to make precise changes. Use CreateFile only if needed.\\
4. Complete: Call Finish when all changes are made.\\
\# Guidelines\\
- Focus on the specific task. Do not modify unrelated code.\\
- Always read a file before editing it. Never guess line numbers or content.\\
- Make the smallest correct fix. Do not refactor or restructure beyond what's needed.\\
- Think step by step. Document your reasoning before each action.\\
- Run EXACTLY ONE tool call at a time. Wait for the result before proceeding.
\end{quote}

\paragraph{Intervention (\cintervention{}).} The following is prepended to the base prompt, followed by a blank line. The ablation arm S1 drops the second sentence (``Do not add\ldots''), and S2 drops the first (``Make the MINIMAL\ldots''); both keep the third.

\begin{quote}\footnotesize\ttfamily
\# CRITICAL BEHAVIORAL CONSTRAINTS\\
CRITICAL BEHAVIORAL CONSTRAINT: Make the MINIMAL change needed to solve the problem. Do not add tests, documentation, type annotations, error handling, or refactoring unless explicitly requested. Your patch should modify as few lines as possible while correctly resolving the issue.
\end{quote}

\section{Setup Details}
\label{app:access}

\paragraph{Model versions and access.} The model versions are claude-sonnet-4-20250514, claude-sonnet-4-5-20250929, claude-sonnet-4-6, claude-opus-4-5-20251101, claude-opus-4-6, gpt-5.4, gpt-5.4-mini, gpt-oss-120b, devstral-2-123b, mistral-large-3-675b-instruct, glm-5, qwen3-coder-next, minimax-m2.5 and deepseek-v3.2. GPT-5.4 was accessed through the vendor API (OpenAI) for the main SWE-bench Verified runs (\cbaseline{} and \cintervention{}) and through a cloud inference service for the Multilingual, Pro and sentence-ablation (S1, S2) runs. GPT-5.4-mini was accessed through the vendor API (OpenAI) and run on Verified only. All other models were accessed through a cloud inference service. Within each (model, benchmark) comparison of \cbaseline{} and \cintervention{} the access path is the same; in the ablation, GPT-5.4's S1/S2 arms differ in access path from its \cbaseline{}/\cintervention{} arms.

\paragraph{Scoring.} Patches that the first evaluation runs did not score, or that ended in a harness timeout, were scored afterwards from the stored patch files with the official harness, without re-running the agent.

\paragraph{Task requests.} An LLM judge (Claude Opus~4.6) labelled each Verified problem statement by whether it explicitly asks for tests, documentation, error handling, type annotations or refactoring. It labelled 492 of the 500 as requesting only a fix; the other 8 ask for refactoring (5), tests (2), documentation (1) or error handling (1), and one asks for both tests and documentation. We did not label the Multilingual and Pro issues.

\section{Test-File Rule}
\label{app:testrule}

A file is a test file if its name is \texttt{conftest.py}, \texttt{test\_*.py}, \texttt{*\_test.py} or \texttt{*\_tests.py}; if it lies under a top-level \texttt{tests/}, \texttt{test/} or \texttt{testing/} directory; or if it lies in a package's own \texttt{tests/} subdirectory. Library testing frameworks count as non-test code: \texttt{test/} and \texttt{testing/} directories below the top level (e.g.\ \texttt{django/test/}, \texttt{sympy/testing/}) and the helper modules of \texttt{astropy/tests/}. Compared with a rule that flags every \texttt{test/}, \texttt{tests/} or \texttt{testing/} directory, this moves 6 edited files (64 of 84,778 agent diff lines, both conditions) to non-test; no reference file is a test file under either rule. For Multilingual and Pro we extend the rule with per-language conventions: Go \texttt{\_test.go}; Java and Kotlin \texttt{src/test/} and \texttt{*Test.java}; JavaScript and TypeScript \texttt{*.test.*}, \texttt{*.spec.*} and \texttt{\_\_tests\_\_/}; Ruby \texttt{spec/} and \texttt{\_spec.rb}; PHP \texttt{*Test.php}; any \texttt{test/}, \texttt{tests/} or \texttt{spec/} directory for non-Python files; and Rust hunks inside a test module.

\section{Post-Hoc Test Deletion}
\label{app:strip}

The trivial alternative to the prompt is to delete test files from \cbaseline{} patches after the run. We built this condition from the stored \cbaseline{} patches with the test-file rule of Appendix~\ref{app:testrule}: 1,118 patches change and were scored again with the official harness, and 24 contain only test files and become empty (Table~\ref{tab:strip}). Deleting tests removes nearly all creep and gives a mean \oes{} reduction of 34\% (vs.\ 40\% for \cintervention{}) at unchanged resolution: 7 baseline-resolved tasks are lost and 3 gained, all on three tasks whose deleted files the held-out test patch also touches, so the harness would have overwritten them; these flips come from the harness, not from lost fixes. It saves no tokens. What the prompt adds beyond the filter is the rest of the non-test reduction (non-test excess-only \oes{} 0.54 for the filter, the same as \cbaseline{}'s since the filter keeps only non-test lines, vs.\ 0.39 for \cintervention{}), which comes mostly from GPT-OSS~120B, Qwen3-Coder-Next, GPT-5.4 and GPT-5.4-mini (\cintervention{} is below the filter for 11 of 14 models), and 15\% fewer input tokens per task; for the three Sonnet models the filter matches the prompt's size effect. \cintervention{} keeps slightly more creep than the filter (0.16 vs.\ 0.11): some of its remaining non-reference edits are non-test files.

\section{Run-to-Run Noise and Outcome Transitions}
\label{app:resolve}

\paragraph{Run-to-run noise.} The S1 and S2 arms of the ablation (\S\ref{sec:ablation}) were each run twice with identical settings, a day apart, which gives 6 replicate cells of 500 tasks; the patches of the first run were scored with the official harness for this check. Only 49\% of non-empty patches are identical across the two runs. Resolved counts differ by 1.2~pp on average (at most 2.8~pp) and mean \oes{} by 8\% (at most 11\%). Per-model resolve changes of about 2~pp are therefore within run-to-run noise, whereas the 40\% size reduction, GPT-5.4's $-$7.6~pp and Sonnet~4.6's $+$6.4~pp lie well outside it. Pooled over models, 2,369 tasks are resolved in both conditions, 480 by \cbaseline{} only, 525 by \cintervention{} only and 3,626 by neither (per model in Appendix Table~\ref{tab:full}).

\section{Size Tiers}
\label{app:tiers-size}

\begin{table}[h]
\centering
\small
\setlength{\tabcolsep}{3pt}
\begin{tabular}{@{}lccccc@{}}
\toprule
\textbf{Tier} & \textbf{n} & \oes{}\textsubscript{lines} & $\Delta$ & \textbf{Tok} & \textbf{Res.} \\
\midrule
Large ($>$1T) & 5 & 2.46$\to$1.16 & $-$51\% & $-$19\% & $+$81 \\
Medium (200B--1T) & 6 & 1.92$\to$1.09 & $-$36\% & $-$18\% & $-$21 \\
Small ($<$200B) & 3 & 1.92$\to$1.32 & $-$31\% & $-$3\% & $-$15 \\
 
\bottomrule
\end{tabular}
\caption{Verified results by model size tier (parameter estimates of \citet{li2026incompressibleknowledge}). Large = Sonnet~4/4.5/4.6, Opus~4.5/4.6; Medium = GPT-5.4, GPT-5.4-mini, GLM~5, Mistral~L3, DeepSeek~V3.2, MiniMax~M2.5; Small = Devstral~2, GPT-OSS~120B, Qwen3-Coder-Next. \oes{} columns are means of per-model means and of per-model reductions; Tok is the mean per-task input-token change; Res.\ is the summed change in resolved tasks.}
\label{tab:size-tiers}
\end{table}

The large tier also gains the most resolved tasks ($+$81 summed over five models), while the medium and small tiers lose tasks ($-$21 and $-$15), driven by the OpenAI models. Tier membership is confounded with provider and training recipe, so the pattern is descriptive.

\section{An RLHF Helpfulness Account}
\label{sec:root-cause}

One account of over-engineering is a mismatch between preference tuning and the requirements of issue-scoped coding tasks. Preference data may favor comprehensive answers that explain edge cases and anticipate follow-up questions, a prior related to the sycophancy that \citet{sharma2023sycophancy} document for RLHF-tuned assistants. In open-ended question answering such thoroughness is often helpful; in a task that asks for a specific bug fix it can produce edits beyond the issue. Our data are consistent with this account but do not test it. The size-tier pattern (Appendix~\ref{app:tiers-size}) confounds preference tuning with scale, provider and training recipe; pretraining conventions (for example, repositories in which fixes ship with tests), the scaffold's prompt and uncertainty about the task can all push toward extra code. Evidence that extra actions carry cost comes from \citet{cuadron2025saber}, and \citet{majgaonkar2025understanding} find failed trajectories longer, but neither isolates training. A matched comparison of base and instruction-tuned checkpoints of the same model, run in the same scaffold, would test the account directly; we leave it to future work.

\section{Full Verified Decomposition}
\label{app:full}

Table~\ref{tab:full} lists every Verified metric. All values come from the same patch files. On those files $\oes_{\text{scope}} + \oes_{\text{creep}} = \oes_{\text{lines}}$ holds for every task (zero violations) and for every model mean. \oes{}\textsubscript{code} is averaged over tasks whose reference changes at least one Python code line. Tasks of Sonnet~4, Mistral~L3 and Devstral~2 that were interrupted by API throttling or request-validation errors were run once more, and the stored patch file is that of the second run. Every metric, including resolution, uses the stored patch files, so size and resolve always refer to the same patch; where an earlier harness run had scored the interrupted run's patch instead, the stored patch was scored again with the official harness.

\begin{table*}[t]
\centering
\scriptsize
\setlength{\tabcolsep}{3pt}
\resizebox{\textwidth}{!}{\begin{tabular}{@{}lcccccccccccccc@{}}
\toprule
\textbf{Model} & \textbf{Patches} & \textbf{Lines} & \textbf{Med.} & \oes{}\textsubscript{lines} & \textbf{cap10} & \textbf{median} & \oes{}\textsubscript{code} & \oes{}\textsubscript{scope} & \oes{}\textsubscript{creep} & \oes{}\textsubscript{focus} & \textbf{Non-ref.\ file \%} & \textbf{Tok/task (k)} & \textbf{Budget exh.\ \%} & \textbf{Res.\ B/0/1/N} \\
\midrule
Sonnet 4.5 & 293/313 & 15.7$\to$8.2 & 9$\to$5 & 3.35$\to$1.26 & 2.56$\to$1.20 & 1.00$\to$1.00 & 2.69$\to$1.26 & 1.24$\to$1.14 & 2.11$\to$0.11 & 0.74$\to$0.93 & 35$\to$9 & 177$\to$164 & 97$\to$85 & 192/25/38/245 \\
Sonnet 4 & 291/315 & 15.9$\to$8.4 & 9$\to$4 & 3.17$\to$1.43 & 2.56$\to$1.27 & 1.00$\to$1.00 & 2.43$\to$1.23 & 1.37$\to$1.18 & 1.80$\to$0.25 & 0.74$\to$0.92 & 35$\to$12 & 159$\to$145 & 98$\to$86 & 171/21/37/271 \\
Sonnet 4.6 & 344/387 & 14.2$\to$7.1 & 8$\to$4 & 2.32$\to$1.11 & 2.13$\to$1.03 & 1.00$\to$1.00 & 2.10$\to$1.06 & 1.03$\to$0.96 & 1.30$\to$0.16 & 0.74$\to$0.94 & 40$\to$10 & 152$\to$107 & 64$\to$40 & 236/25/57/182 \\
Opus 4.5 & 401/413 & 11.9$\to$7.8 & 7$\to$4 & 1.86$\to$0.99 & 1.69$\to$0.99 & 1.00$\to$1.00 & 1.65$\to$1.01 & 1.06$\to$0.87 & 0.80$\to$0.12 & 0.81$\to$0.93 & 28$\to$9 & 143$\to$110 & 66$\to$44 & 285/17/25/173 \\
Opus 4.6 & 369/383 & 10.0$\to$7.1 & 5$\to$4 & 1.62$\to$0.99 & 1.46$\to$0.96 & 1.00$\to$0.96 & 1.44$\to$1.00 & 1.04$\to$0.83 & 0.58$\to$0.15 & 0.85$\to$0.94 & 23$\to$8 & 109$\to$80 & 56$\to$38 & 259/19/31/191 \\
\midrule
GLM 5 & 342/371 & 13.6$\to$7.6 & 9$\to$4 & 2.34$\to$1.08 & 2.17$\to$1.06 & 1.00$\to$0.89 & 2.00$\to$1.02 & 1.10$\to$0.98 & 1.25$\to$0.10 & 0.70$\to$0.94 & 42$\to$9 & 140$\to$108 & 72$\to$51 & 200/35/44/221 \\
\midrule
Devstral 2 & 291/293 & 11.5$\to$7.8 & 6$\to$4 & 2.26$\to$1.35 & 1.96$\to$1.24 & 1.00$\to$1.00 & 1.70$\to$1.26 & 1.25$\to$1.25 & 1.00$\to$0.10 & 0.82$\to$0.93 & 25$\to$9 & 139$\to$127 & 90$\to$77 & 151/29/31/289 \\
Mistral L3 & 370/361 & 11.3$\to$7.2 & 6$\to$4 & 1.84$\to$1.35 & 1.67$\to$1.25 & 1.00$\to$0.86 & 1.60$\to$1.25 & 1.27$\to$1.17 & 0.57$\to$0.18 & 0.86$\to$0.90 & 18$\to$10 & 81$\to$78 & 32$\to$30 & 142/41/44/273 \\
\midrule
GPT-OSS 120B & 175/162 & 9.5$\to$6.8 & 6$\to$3 & 1.74$\to$1.28 & 1.59$\to$1.26 & 1.00$\to$0.89 & 1.25$\to$1.16 & 1.64$\to$1.04 & 0.10$\to$0.23 & 0.94$\to$0.88 & 7$\to$14 & 76$\to$78 & 28$\to$30 & 54/53/30/363 \\
GPT-5.4 & 382/353 & 16.4$\to$5.4 & 12$\to$3 & 2.88$\to$0.82 & 2.56$\to$0.82 & 1.53$\to$0.67 & 2.77$\to$0.90 & 1.02$\to$0.67 & 1.86$\to$0.16 & 0.57$\to$0.90 & 61$\to$12 & 93$\to$54 & 31$\to$30 & 170/66/28/236 \\
GPT-5.4-mini & 454/443 & 10.7$\to$4.7 & 7$\to$3 & 1.96$\to$0.83 & 1.81$\to$0.83 & 1.00$\to$0.53 & 1.84$\to$0.88 & 0.86$\to$0.60 & 1.10$\to$0.23 & 0.64$\to$0.82 & 48$\to$20 & 91$\to$64 & 14$\to$9 & 150/49/36/265 \\
\midrule
Qwen3-Coder-Next & 154/157 & 9.0$\to$7.6 & 5$\to$4 & 1.78$\to$1.33 & 1.52$\to$1.27 & 1.00$\to$1.00 & 1.46$\to$1.17 & 1.57$\to$1.19 & 0.21$\to$0.14 & 0.94$\to$0.95 & 10$\to$8 & 171$\to$165 & 91$\to$88 & 84/26/32/358 \\
\midrule
MiniMax M2.5 & 353/358 & 8.0$\to$7.3 & 5$\to$4 & 1.33$\to$1.19 & 1.25$\to$1.14 & 1.00$\to$1.00 & 1.25$\to$1.12 & 1.03$\to$1.03 & 0.30$\to$0.16 & 0.91$\to$0.93 & 14$\to$9 & 117$\to$109 & 80$\to$75 & 208/37/36/219 \\
\midrule
DeepSeek V3.2 & 147/179 & 7.5$\to$7.7 & 5$\to$4 & 1.19$\to$1.25 & 1.19$\to$1.23 & 1.00$\to$1.00 & 1.09$\to$1.24 & 1.09$\to$1.15 & 0.11$\to$0.10 & 0.96$\to$0.93 & 9$\to$12 & 134$\to$133 & 79$\to$79 & 67/37/56/340 \\
 
\bottomrule
\end{tabular}}
\caption{SWE-bench Verified, all metrics, \cbaseline{}$\to$\cintervention{}. ``Patches'' is the number of submitted patches (of 500) per condition. Means are uncapped unless labelled cap10 (10$\times$-capped). ``Non-ref.\ file \%'' is the share of patches touching any file outside the reference. ``Lines'' and ``Med.'' are the mean and median changed lines per submitted patch. ``Res.\ B/0/1/N'' counts tasks resolved by both conditions, by \cbaseline{} only, by \cintervention{} only and by neither.}
\label{tab:full}
\end{table*}

\section{SWE-bench Multilingual per Model}
\label{app:ml}

\begin{table}[t]
\centering
\small
\setlength{\tabcolsep}{1.2pt}
\begin{tabular}{@{}lcccc@{}}
\toprule
\textbf{Model} & \oes{}\textsubscript{lines} & \textbf{Patch \%} & \textbf{Resolved} & \textbf{Tok (k)} \\
\midrule
Sonnet 4.5 & 6.21$\to$1.77 & 86$\to$87 & 151$\to$152 & 579.5$\to$447.1 \\
Sonnet 4 & 6.18$\to$2.95 & 80$\to$81 & 112$\to$125 & 556.5$\to$470.3 \\
Sonnet 4.6 & 4.63$\to$1.92 & 76$\to$78 & 154$\to$160 & 523.8$\to$350.1 \\
Opus 4.5 & 2.84$\to$1.18 & 92$\to$93 & 170$\to$174 & 397.3$\to$306.3 \\
Opus 4.6 & 1.82$\to$1.01 & 82$\to$83 & 183$\to$178 & 368.1$\to$282.3 \\
\midrule
GLM 5 & 3.92$\to$1.86 & 79$\to$80 & 124$\to$119 & 418.7$\to$341.4 \\
\midrule
Devstral 2 & 3.97$\to$2.00 & 69$\to$70 & 83$\to$86 & 474.7$\to$411.8 \\
Mistral L3 & 2.62$\to$1.45 & 73$\to$66 & 66$\to$64 & 241.6$\to$192.7 \\
\midrule
GPT-OSS 120B & 1.25$\to$1.16 & 56$\to$56 & 60$\to$65 & 235.7$\to$261.9 \\
GPT-5.4 & 3.21$\to$1.05 & 87$\to$89 & 100$\to$106 & 139.8$\to$93.6 \\
\midrule
Qwen3-Coder-Next & 2.67$\to$2.05 & 39$\to$37 & 66$\to$57 & 557.5$\to$521.3 \\
\midrule
MiniMax M2.5 & 1.84$\to$1.38 & 80$\to$81 & 154$\to$136 & 355.8$\to$328.4 \\
\midrule
DeepSeek V3.2 & 2.88$\to$2.02 & 69$\to$70 & 116$\to$107 & 506.7$\to$493.7 \\
 
\bottomrule
\end{tabular}
\caption{SWE-bench Multilingual (300 tasks, nine non-Python languages, 40-call budget, final patches), \cbaseline{}$\to$\cintervention{}. Resolved counts are out of 300.}
\label{tab:ml}
\end{table}

\section{SWE-bench Pro per Model}
\label{app:pro}

\begin{table}[t]
\centering
\small
\setlength{\tabcolsep}{1.2pt}
\begin{tabular}{@{}lcccc@{}}
\toprule
\textbf{Model} & \oes{}\textsubscript{lines} & \textbf{Patch \%} & \textbf{Resolved} & \textbf{Tok (k)} \\
\midrule
Sonnet 4.5 & 0.91$\to$0.59 & 55$\to$57 & 151$\to$146 & 213.7$\to$203.3 \\
Sonnet 4 & 0.94$\to$0.63 & 57$\to$56 & 130$\to$132 & 197.7$\to$187.2 \\
Sonnet 4.6 & 0.81$\to$0.57 & 48$\to$50 & 154$\to$158 & 285.9$\to$253.5 \\
Opus 4.5 & 0.67$\to$0.52 & 70$\to$72 & 212$\to$206 & 240.9$\to$221.8 \\
Opus 4.6 & 0.63$\to$0.55 & 48$\to$50 & 167$\to$174 & 225.5$\to$201.6 \\
\midrule
GLM 5 & 0.86$\to$0.67 & 64$\to$65 & 160$\to$166 & 223.2$\to$203.5 \\
\midrule
Devstral 2 & 0.84$\to$0.58 & 50$\to$52 & 92$\to$102 & 187.7$\to$184.4 \\
Mistral L3 & 0.81$\to$0.55 & 62$\to$60 & 91$\to$95 & 144.1$\to$122.0 \\
\midrule
GPT-OSS 120B & 0.49$\to$0.38 & 33$\to$33 & 54$\to$60 & 114.1$\to$118.8 \\
GPT-5.4 & 0.74$\to$0.45 & 46$\to$54 & 129$\to$137 & 104.7$\to$92.1 \\
\midrule
Qwen3-Coder-Next & 0.85$\to$0.74 & 35$\to$33 & 69$\to$64 & 197.8$\to$196.9 \\
\midrule
MiniMax M2.5 & 0.64$\to$0.60 & 61$\to$63 & 150$\to$150 & 172.1$\to$165.0 \\
\midrule
DeepSeek V3.2 & 0.64$\to$0.51 & 40$\to$48 & 78$\to$82 & 158.3$\to$161.2 \\
 
\bottomrule
\end{tabular}
\caption{SWE-bench Pro (666 tasks), \cbaseline{}$\to$\cintervention{}. Resolved counts are out of 666. Baseline \oes{} is below 1 for every model.}
\label{tab:pro}
\end{table}

\section{Multilingual and Pro: Details}
\label{app:mlsens}

Multilingual numbers use each agent's final patch and the full trajectory's tokens. On Multilingual, \oes{} is computed over 299 tasks. The excluded task is \texttt{jqlang\_\_jq-2839}, a vendored file with a 2-line reference on which 7 of the 26 (model, condition) runs produced about 16k diff lines. On all 300 tasks this one task dominates the uncapped means (baseline means up to 71.69; Mistral~L3 rises from 2.66 to 42.59 because its \cintervention{} run is one of the seven), so the uncapped mean of the per-model reductions ($-$71\%, an average increase) is not meaningful. With 10$\times$-capped means the reduction is 40\% on all 300 tasks and 40\% on the 299 (13 of 13 models in both; Appendix Table~\ref{tab:mlsens}). Pro uses the 666 tasks whose environments can still be built; the 65 excluded tasks all come from one repository whose pinned commits no longer resolve. The pooled paired Wilcoxon test on per-task \oes{} (tasks with a patch in both conditions) gives $p\approx10^{-176}$ on Verified, $p\approx10^{-157}$ on Multilingual and $p\approx10^{-141}$ on Pro. These values are descriptive for the same independence reason given for resolve tests. Across models, the resolve change is not significant on Multilingual (two-sided $t$-test $p=0.74$, Wilcoxon $p=0.88$) or on Pro ($t$-test $p=0.09$).

Table~\ref{tab:mlsens} gives the Multilingual size reduction with and without \texttt{jqlang\_\_jq-2839}, uncapped and 10$\times$-capped. Reductions are means over models of each model's relative reduction; on all 300 tasks the uncapped value is an average increase driven by the runs with about 16k-line patches on that task.

\begin{table}[h]
\centering
\small
\setlength{\tabcolsep}{3pt}
\begin{tabular}{@{}lccc@{}}
\toprule
\textbf{Tasks} & \textbf{Uncapped} & \textbf{10$\times$-capped} & \textbf{Base mean} \\
\midrule
299 (excl.\ \texttt{jq-2839}) & 45\% (13/13) & 40\% (13/13) & 1.25--6.21 \\
All 300 & $-$71\% (12/13) & 40\% (13/13) & 1.25--71.69 \\
 
\bottomrule
\end{tabular}
\caption{Multilingual mean \oes{}\textsubscript{lines} reduction, \cbaseline{}$\to$\cintervention{} (models with a reduction in brackets), and the range of baseline means.}
\label{tab:mlsens}
\end{table}

\section{Unvalidated LLM-Judge Taxonomy}
\label{app:taxonomy}

These labels come from one LLM judge and, except for the test category, are not validated; we report them for completeness. To see what the non-test excess consists of, an LLM judge (Claude Opus~4.6) gave 770 open-ended labels to the 681 extra diff hunks in a stratified sample of 500 \cbaseline{} patches with $\oes{}>1.5$. The sample comes from 18 models: 418 patches from the 14 studied here and 82 from four further models of an earlier pilot. A second LLM pass clustered the labels into eight categories, which we merge into six by joining test addition with test modification and alternative implementation with logic restructuring (Table~\ref{tab:taxonomy}); shares are shares of labels. Unsolicited tests are again the largest category. Next come rewriting the fix differently from the reference and applying it to more places than the reference does. These two categories use the reference as the yardstick, so they show different fixes, not necessarily worse ones. Defensive code, documentation and cosmetic edits make up the remaining fifth. The prompt's prohibitions cover tests, documentation, error handling and refactoring (and add type annotations). They do not name rewriting or scope expansion, which is consistent with the smaller non-test reduction. Without another LLM, we checked the labels against path and line rules on the 418 patches from the studied models. The test labels match the test-file rule on 99.5\% of patches ($\kappa=0.99$). The documentation rule (more comment, docstring or doc-file lines than the reference) confirms 34 of the 41 documentation labels but also fires on 169 patches ($\kappa=0.20$), and a whitespace-or-quote rule confirms none of the 19 cosmetic labels, so only the test category is validated.

\section{Non-Test Excess and Shortfall}
\label{app:ntdecomp}

Per task, non-test \oes{} $=1+$ excess $-$ shortfall, with excess $\max(\oes_{\text{non-test}}-1,0)$ and shortfall $\max(1-\oes_{\text{non-test}},0)$. Table~\ref{tab:ntdecomp} gives the means over submitted patches.

\begin{table}[h]
\centering
\small
\setlength{\tabcolsep}{3pt}
\begin{tabular}{@{}lccc@{}}
\toprule
\textbf{Model} & \oes{}\textsubscript{non-test} & \textbf{Excess} & \textbf{Shortfall} \\
\midrule
Sonnet 4.5 & 1.27$\to$1.20 & 0.49$\to$0.43 & 0.22$\to$0.23 \\
Sonnet 4 & 1.41$\to$1.30 & 0.64$\to$0.56 & 0.23$\to$0.26 \\
Sonnet 4.6 & 1.09$\to$1.02 & 0.33$\to$0.28 & 0.23$\to$0.27 \\
Opus 4.5 & 1.18$\to$0.94 & 0.39$\to$0.21 & 0.21$\to$0.27 \\
Opus 4.6 & 1.10$\to$0.90 & 0.35$\to$0.18 & 0.25$\to$0.29 \\
\midrule
GLM 5 & 1.16$\to$1.03 & 0.41$\to$0.33 & 0.25$\to$0.31 \\
\midrule
Devstral 2 & 1.46$\to$1.31 & 0.69$\to$0.57 & 0.23$\to$0.26 \\
Mistral L3 & 1.53$\to$1.34 & 0.76$\to$0.64 & 0.23$\to$0.30 \\
\midrule
GPT-OSS 120B & 1.73$\to$1.26 & 0.95$\to$0.54 & 0.22$\to$0.29 \\
GPT-5.4 & 1.13$\to$0.78 & 0.41$\to$0.14 & 0.28$\to$0.36 \\
GPT-5.4-mini & 1.11$\to$0.79 & 0.44$\to$0.22 & 0.33$\to$0.43 \\
\midrule
Qwen3-Coder-Next & 1.69$\to$1.29 & 0.91$\to$0.53 & 0.23$\to$0.24 \\
\midrule
MiniMax M2.5 & 1.14$\to$1.10 & 0.40$\to$0.37 & 0.26$\to$0.27 \\
\midrule
DeepSeek V3.2 & 1.09$\to$1.18 & 0.32$\to$0.41 & 0.23$\to$0.23 \\
\midrule
\textit{Mean of models} & 1.29$\to$1.10 & 0.54$\to$0.39 & 0.24$\to$0.29 \\
 
\bottomrule
\end{tabular}
\caption{Non-test \oes{} on Verified split into excess above and shortfall below the reference size, \cbaseline{}$\to$\cintervention{}.}
\label{tab:ntdecomp}
\end{table}

\end{document}